# Competing spin torques and current-polarity-controlled deterministic switching of antiferromagnets

Yizhuo Song[1], Jiahao Shentu[1], Chen Wang[1], Qing Zhang[1] and Jia Zhang[1*]

*[1]School of Physics and Wuhan National High Magnetic Field Center, Huazhong University of Science and Technology, 430074 Wuhan, China*

[*]jiazhang@hust.edu.cn.

## Abstract

Antiferromagnets (AFMs) with vanishing net moment and ultrafast spin dynamics are promising for spintronics. In particular, low-symmetry AFMs may host self-torques and a finite Dzyaloshinskii-Moriya interaction (DMI), offering additional opportunities for electrically writing antiferromagnetic order. However, an intuitive physical picture of current-induced Néel vector switching remains unclear. Here, we develop a theory for two-sublattice AFMs and identify distinct field-like (FL) and damping-like (DL) current-polarity-dependent switching mechanisms. For FL switching, a staggered field couples linearly to the Néel vector to overcome the anisotropy barrier, while the DMI converts a uniform field into an effective staggered one. For DL switching, an antidamping-like (ADL) mechanism competes with Gilbert damping and is complemented by a DMI-mediated ADL mechanism. We derive unified selection criteria and closed-form switching thresholds, corroborated by first-principles calculations and stochastic spin-dynamics simulations of altermagnetic CrSb films. In agreement with our theory, CrSb(11-20) exhibits current-polarity-dependent switching via the direct and DMI-mediated FL mechanisms and, for a sufficiently strong DL torque, via the direct ADL mechanism. The selection criteria are necessary but not sufficient. When the FL and DL torques favor opposite states, the final state can become random unless the magnetic parameters or the current direction makes one torque dominate. Our theory provides fresh insight into experiments on antiferromagnetic spin dynamics.

*Introduction*—Electrical writing of magnetic orders is a central phenomenon in spintronics. For instance, an antiferromagnetic (AFM) memory stores information in the direction of the Néel vector and requires fast and reliable current-induced switching [1,2]. In particular, altermagnets combine compensated antiferromagnetic order with nonrelativistic spin splitting in momentum space [3,4], enabling all-electrical writing and reading of antiferromagnetic order.

Current-induced spin torques are the primary mechanism for electrically writing magnetic orders [5]. In AFMs, different forms of on-site torques on the spin sublattices can drive distinct spin dynamics [5–7]. In $PT$ AFMs such as CuMnAs, the current-induced effective field is staggered and rotates the Néel vector directly [8,9]. By contrast, the spin current injected by a heavy metal (HM) via the spin Hall effect (SHE) acts equally on both sublattices and, without the Dzyaloshinskii-Moriya interaction (DMI), does not contribute to current-polarity-dependent switching [7]. In altermagnets with broken inversion symmetry, self-torques may arise even without spin-current injection from a heavy metal [7].

Electrical switching [10–12] and unconventional spin-orbit torques (SOTs) [13,14] of altermagnets have been demonstrated, and various mechanisms have been proposed [15,16]. Several theoretical studies have attempted to establish a universal symmetry-based criterion for Néel vector switching [17–19]. Threshold currents are known without DMI [17,20], and the DMI couples the Néel vector linearly to a spin polarization [18] or magnetic field [21]. However, for AFMs with DMI, existing theories provide no direct physical insight into the field-like (FL) and damping-like (DL) switching mechanisms, nor do they directly relate the threshold current density to the magnetic parameters. Moreover, low symmetry may permit a finite DMI in AFMs [22,23], including altermagnets [24], and at AFM surfaces and interfaces. A unified theory of Néel vector switching in two-sublattice AFMs is therefore needed.

In this Letter, we provide a general theory of spin-torque switching of two-sublattice antiferromagnets. It applies to $T\tau$ AFMs, $PT$ AFMs, altermagnets, and other exchange-dominated two-sublattice AFMs, as well as thin-film or interface structures. We reveal that four distinct mechanisms can drive deterministic Néel vector switching by the current polarity. We show that, when the FL and DL torques compete, the final state can become random unless the magnetic parameters or the current direction makes one torque dominate. For ultrathin CrSb films of two orientations, first-principles torques and spin-dynamics simulations validate our theory.

*Model*—We describe the Néel vector dynamics under current-induced spin torques by coupled Landau-Lifshitz-Gilbert (LLG) equations for the two sublattices $\mathbf{m}_\mathrm{A}$ and $\mathbf{m}_\mathrm{B}$:

$$\frac{d\mathbf{m}_i}{dt} = -\gamma\, \mathbf{m}_i \times \mathbf{B}_i + \alpha\, \mathbf{m}_i \times \frac{d\mathbf{m}_i}{dt} + \gamma J\, \mathbf{m}_i \times \mathbf{b}_i(\mathbf{m}_i), \qquad i = A, B \qquad (1)$$

where $\gamma$ is the gyromagnetic ratio, $\alpha$ is the Gilbert damping, $J$ is the current density, and $\mathbf{b}_\mathrm{i}$ includes the FL and DL fields per unit current density. The effective magnetic fields follow from the magnetic energy, $\mathbf{B}_\mathrm{i}=-(1/m)\partial E/\partial \mathbf{m}_\mathrm{i}$ ($m$ is the sublattice magnetic moment), whose form is constrained by symmetry. For altermagnetic CrSb thin films with DMI, it reads (Supplemental Material [25], Sec. S1):

$$\frac{E}{m} = B_\mathrm{exc}\, \mathbf{m}_A \cdot \mathbf{m}_B + \mathbf{B}_D \cdot (\mathbf{m}_A \times \mathbf{m}_B) + \sum_{i=A,B} \left( \frac{B_{Kx}}{2} m_{ix}^2 + \frac{B_{Ky}}{2} m_{iy}^2 \right) \qquad (2)$$

The DMI field $\mathbf{B}_\mathrm{D}$ and anisotropy $B_{Kx,y}$ typically arise at first and second order in spin-orbit coupling, respectively, and both are much smaller than the exchange field $B_\mathrm{exc}$. The sublattices are therefore only slightly canted, and we introduce the Néel vector $\mathbf{n}=(\mathbf{m}_\mathrm{A}-\mathbf{m}_\mathrm{B})/2$ and the net magnetic moment direction $\mathbf{m}=(\mathbf{m}_\mathrm{A}+\mathbf{m}_\mathrm{B})/2$. In the following we distinguish field-like ($T$-odd torques, $T$-even fields) and damping-like ($T$-even torques, $T$-odd fields) mechanisms of current-polarity-dependent switching.

*Field-like mechanism*—The current-induced effective fields $\mathbf{h}_\mathrm{i}=-J\mathbf{b}_\mathrm{i}$ on the two sublattices can be written as $\mathbf{h}_\mathrm{A}=\mathbf{B}_\mathrm{u}+\mathbf{B}_\mathrm{s}$ and $\mathbf{h}_\mathrm{B}=\mathbf{B}_\mathrm{u}-\mathbf{B}_\mathrm{s}$ with the uniform part $\mathbf{B}_\mathrm{u}$ and the staggered part $\mathbf{B}_\mathrm{s}$. Their form depends on the symmetry connecting the sublattices [7]: fully uniform in $T\tau$ AFMs (fractional translation), fully staggered in $PT$ AFMs (inversion), and in general mixed in altermagnets with broken inversion symmetry. For $|\mathbf{m}| \ll 1$ the dominant exchange interaction gives:

$$\dot{\mathbf{n}} = 2\gamma B_{\mathrm{exc}}\, \mathbf{n} \times (\mathbf{m} - \mathbf{m}_{\mathrm{eq}}), \qquad \mathbf{m}_{\mathrm{eq}} = \frac{\mathbf{B}_u^{\perp} + \mathbf{n} \times \mathbf{B}_D}{2B_{\mathrm{exc}}} \tag{3}$$

where $\perp$ denotes the component perpendicular to $\mathbf{n}$. The Néel vector rotates whenever the canting $\mathbf{m}$ deviates from its equilibrium value $\mathbf{m}_{\mathrm{eq}}$. The nonzero DMI alone already produces the weak canting moment $\mathbf{m}=\mathbf{n}\times\mathbf{B}_{\mathrm{D}}/(2B_{\mathrm{exc}})$. Eliminating $\mathbf{m}$ leaves an effective energy for $\mathbf{n}$ (Supplemental Material [25], Sec. S2):

$$\varepsilon(\mathbf{n}) = -\frac{|\mathbf{B}_u^{\perp} + \mathbf{n} \times \mathbf{B}_D|^2}{2B_{\mathrm{exc}}} - 2\, \mathbf{B}_s \cdot \mathbf{n} + B_{Kx} n_x^2 + B_{Ky} n_y^2 \tag{4}$$

The cross term between the DMI and the uniform field in Eq. (4) produces an energy term linear in $\mathbf{n}$. It has a similar form to a staggered field, so the total effective staggered field is:

$$\mathbf{B}_s^{\mathrm{eff}} = \mathbf{B}_s + \frac{\mathbf{B}_D \times \mathbf{B}_u}{2B_{\mathrm{exc}}} \tag{5}$$

The DMI thus converts a uniform field (which can also be an external magnetic field [21]) into a staggered field by the conversion factor $B_{\mathrm{D}}/(2B_{\mathrm{exc}})$. The condition for FL deterministic switching of $\mathbf{n}$ is therefore a nonzero product $\mathbf{B}_s^{\mathrm{eff}} \cdot \mathbf{n}$. In Eq. (5), we refer to the staggered field as the direct FL mechanism [Fig. 1(a)] and to the second term as the DMI-mediated FL switching mechanism [Fig. 1(b)].

In HM/AFM bilayers, the conventional SHE-SOT injects a spin current with polarization $\boldsymbol{\sigma}$, which generates the FL torque $\mathbf{m}\times\boldsymbol{\sigma}$ and the DL torque $\mathbf{m}\times(\mathbf{m}\times\boldsymbol{\sigma})$ [29,30]. Typically, $\boldsymbol{\sigma} = \eta\hat{\mathbf{z}}\times\hat{\mathbf{j}}$ with the current direction $\hat{\mathbf{j}}$ and the sign $\eta$ of the spin Hall angle. The conventional SHE-SOT then generates a uniform field parallel to this polarization $\mathbf{B}_{\mathrm{u}}=-Jb_{\mathrm{FL}}\boldsymbol{\sigma}$. The condition for SHE-SOT-driven FL deterministic Néel vector switching is therefore a nonzero triple product: $\mathbf{n}\cdot(\mathbf{B}_{\mathbf{D}}\times\boldsymbol{\sigma})$ in AFMs with DMI [18].

The current-induced staggered field needs to overcome the magnetic energy barrier, and the critical current density for the FL switching mechanism is:

$$J_c = \frac{|B_K| \pm B_D^2/(2B_{\mathrm{exc}})}{|[\boldsymbol{b}_{\boldsymbol{s}} + \mathbf{B}_D \times \boldsymbol{b}_u/(2B_{\mathrm{exc}})] \cdot \mathbf{n}|} \tag{6}$$

where $B_{\mathrm{K}}$ is the anisotropy field of the easy axis, the plus (minus) sign holds for an easy axis perpendicular (parallel) to $\mathbf{B}_{\mathrm{D}}$, and $\boldsymbol{b}_{\mathrm{s}}$ and $\boldsymbol{b}_{\mathrm{u}}$ are the current-induced staggered and uniform fields per unit current density.

*Antidamping mechanism*—To linear order in $\mathbf{m}_{\mathrm{A}}$ and $\mathbf{m}_{\mathrm{B}}$, the current-induced effective fields of the DL torque ($T$-even torque) can be written as two parts in matrix form: $\mathbf{b}_{\mathrm{A}}=(S+U)\mathbf{m}_{\mathrm{A}}$ and $\mathbf{b}_{\mathrm{B}}=(S-U)\mathbf{m}_{\mathrm{B}}$, where the matrix $S$ contains the coefficients that are equal and the staggered matrix $U$ those that are opposite on the two sublattices. The antisymmetric part of $U$ can be described by the following staggered DL vector $\mathbf{p}$ and leads to the antidamping switching mechanism:

$$\mathbf{p} = \left(U_{zy} - U_{yz},\ U_{xz} - U_{zx},\ U_{yx} - U_{xy}\right) \tag{7}$$

The corresponding DL torque pulls $\mathbf{m}_{\mathrm{A}}$ toward $+J\mathbf{p}$ and $\mathbf{m}_{\mathrm{B}}$ toward $-J\mathbf{p}$ [Fig. 1(c)]. Both contributions rotate the Néel vector $\mathbf{n}$ toward $+J\mathbf{p}$. This torque acts as a negative damping for the state with $\mathbf{n}$ antiparallel to $J\mathbf{p}$. The antisymmetric part of $S$ likewise defines a uniform DL vector $\mathbf{q}$, which acts on the weak moment $\mathbf{m}$ [Fig. 1(d)]. The overall damping of $\mathbf{n}$ changes by $J(\mathbf{n}\cdot\mathbf{p} + \mathbf{m}\cdot\mathbf{q})/(2B_{\mathrm{exc}})$, which, with the weak moment of the DMI, gives the effective damping (Sec. S2):

$$\alpha_{\mathrm{eff}} = \alpha + \frac{J\,\mathbf{n}\cdot\mathbf{p}_{\mathrm{eff}}}{2B_{\mathrm{exc}}}, \quad \mathbf{p}_{\mathrm{eff}} = \mathbf{p} + \frac{\mathbf{B}_{\mathrm{D}}\times\mathbf{q}}{2B_{\mathrm{exc}}}. \tag{8}$$

The DMI thus converts a uniform DL vector into a staggered one, with the same factor $B_{\mathrm{D}}/(2B_{\mathrm{exc}})$ as in Eq. (5). Unlike $\mathbf{B}_{\mathrm{s}}^{\mathrm{eff}}$, which contributes to the magnetic energy, $\mathbf{p}_{\mathrm{eff}}$ competes with the Gilbert damping. We refer to the first term in Eq. (8) as the direct antidamping-like (ADL) and to the second one as the DMI-mediated ADL mechanism. Up to small anisotropy corrections, the state with $\mathbf{n}$ antiparallel to $J\mathbf{p}_{\mathrm{eff}}$ becomes unstable when $J|\mathbf{n}\cdot\mathbf{p}_{\mathrm{eff}}|>2\alpha B_{\mathrm{exc}}$. A vector $\mathbf{p}_{\mathrm{eff}}$ along the easy axis therefore provides a deterministic torque whose direction follows the current polarity, similar to the spin-transfer torques with a fixed polarization [31–33]. Therefore, the current density thresholds for the ADL mechanism scale as:

$$J_c \approx \frac{2\alpha B_{\mathrm{exc}}}{|\mathbf{n}\cdot\mathbf{p}_{\mathrm{eff}}|}. \tag{9}$$

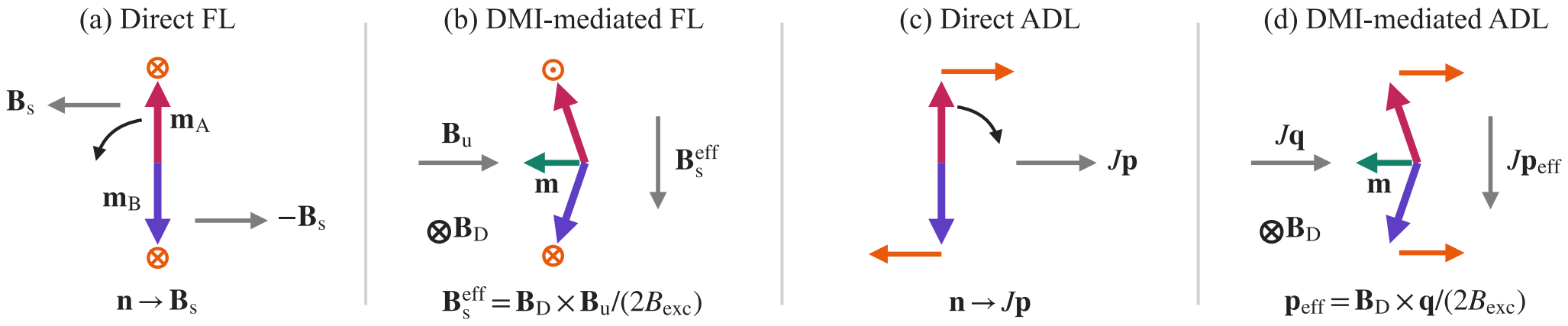

FIG. 1. (a) Direct FL mechanism. A staggered field exerts equal torques (orange) on the two sublattices. (b) DMI-mediated FL mechanism. A uniform field acts on the weak moment $\mathbf{m}$ of the DMI like a staggered field $\mathbf{B}_s^{\text{eff}}$. (c) Direct antidamping mechanism. A staggered DL vector $\mathbf{p}$ drives $\mathbf{n}$ toward $+J\mathbf{p}$. (d) DMI-mediated ADL mechanism. A uniform DL vector $\mathbf{q}$ acts on $\mathbf{m}$ like a staggered $\mathbf{p}_{\text{eff}}$.

The unified criterion for deterministic switching by the current polarity is now readily understood. We write the FL torque as $\mathbf{m} \times \boldsymbol{\sigma}_F$ and the DL torque as $\mathbf{m} \times (\mathbf{m} \times \boldsymbol{\sigma}_{DL})$, with $\boldsymbol{\sigma}_F$ and $\boldsymbol{\sigma}_{DL}$ the spin-torque polarizations, arising from the self-torque of the AFM itself, the SHE in a heavy metal, or another spin-polarized layer. The direct mechanisms require a staggered polarization with a component parallel to the Néel vector, i.e., $(\mathbf{n} \cdot \boldsymbol{\sigma}_{F/DL,s}) \neq 0$. The DMI-mediated mechanisms require a finite DMI and a uniform polarization whose converted part $\mathbf{B}_D \times \boldsymbol{\sigma}_{F/DL,u}$ has a component parallel to the Néel vector, i.e., $\mathbf{n} \cdot (\mathbf{B}_D \times \boldsymbol{\sigma}_{F/DL,u}) \neq 0$. Section S2 lists the mechanisms allowed in each class of AFMs.

In the following, we apply this theory to altermagnetic CrSb thin films with two crystal orientations and validate its predictions by first-principles calculations [34–40] and stochastic spin-dynamics simulations [41,42] at 300 K (Secs. S5 and S7). Although the FL or ADL mechanism alone may drive switching, their coexistence can either enhance it through cooperation or suppress it through competition, depending on the relative sign of $\mathbf{n} \cdot \mathbf{B}_s^{\text{eff}}$ and $J\mathbf{n} \cdot \mathbf{p}_{\text{eff}}$.

*CrSb films as an example, symmetry argument*—CrSb is a metallic altermagnet with a Néel temperature of about 700 K [43]. In bulk CrSb, each Cr atom is an inversion center, so the on-site SOT vanishes. Inversion symmetry is broken in CrSb(1-100) and CrSb(11-20) thin films [44,45], generating on-site self-torques on the Cr atoms. Both CrSb(1-100) and CrSb(11-20) share the $mm2$ nonmagnetic point group ($M_z$ is broken by an asymmetric surface or interface) and a $y$ easy axis based on our first-principles calculations ($x \parallel [0001]$, $z$ normal to the film). The symmetry-constrained DMI vectors are along $y$ and $z$ for CrSb(1-100) and CrSb(11-20), respectively. For CrSb(11-20), the lowest-order coupling between $n_y$ and the in-plane electric field ($E_x$, $E_y$) allowed by spin-group symmetry (Appendix A) is $n_yE_y$. Accordingly, only a current with a $y$ component can select $\pm n_y$ states according to its polarity via all four mechanisms. In CrSb(1-100), a linear term is absent and the lowest-order term is $n_y(aE_x^2 + bE_y^2)$. The final state can therefore be selected only at second order in current density $J$, independent of current polarity (Appendix B).

*Application of the theory criterion*—Table I (Appendix A) compares $\mathbf{B}_s^{\text{eff}}$ and $\mathbf{p}_{\text{eff}}$, based on calculated torkances. The criterion is satisfied only for CrSb(11-20) with $E \parallel y$. In the other three cases (CrSb(11-20) with $E \parallel x$, and CrSb(1-100) with $E \parallel x$ or $E \parallel y$), the two vectors vanish or are perpendicular to the easy axis, and the simulations confirm that the current polarity selects no final state.

*Deterministic switching by current polarity with either FL or DL alone*—In CrSb(11-20) with $E \parallel y$, the staggered field $\mathbf{B}_s^{\text{eff}}$ points along the easy axis. The FL torque alone then enables polarity-dependent writing by the direct FL mechanism: a positive current eliminates the $+y$ state, whereas a negative current eliminates the $-y$ state [Figs. 2(a) and 2(c)], as expected for $\mathbf{B}_s^{\text{eff}} \parallel -\hat{y}$ at $J > 0$. Conversely, when evaluated at twice the calculated $\mathbf{p}_{\text{eff}}$, the DL torque alone drives $\mathbf{n}$ toward $+J\mathbf{p}_{\text{eff}}$ (with $\mathbf{p}_{\text{eff}} \parallel +\hat{y}$) via the direct ADL mechanism, and thus writes the opposite states [Figs. 2(b) and 2(d)]. The switching thresholds at $T=0$ agree with the theory [lines in Figs. 2(e) and 2(f)] and confirm these two mechanisms. The FL threshold is independent of $\alpha$, whereas the antidamping threshold increases nearly linearly with $\alpha$ [Fig. 2(e)]. The latter line ends at $\alpha \approx 0.010$, because the uniform DL torque tilts $\mathbf{n}$ away from the easy axis and thereby limits $\mathbf{n} \cdot \mathbf{p}_{\text{eff}}$. For the calculated $\mathbf{p}_{\text{eff}}$, this limit is $\alpha=0.0051$, slightly below the calculated $\alpha=0.0059$. Doubling $\mathbf{p}_{\text{eff}}$ is equivalent to halving $\alpha$ (Appendix B). For $|D| \leq 1.5D_0$, both thresholds vary by less than 4% [Fig. 2(f)], because the calculated DMI is small.

The DMI becomes decisive when switching is driven solely by conventional SHE-SOT. For $E \parallel y$, both FL and DL spin-torque polarizations $\boldsymbol{\sigma}_{\text{F,DL}} \parallel x$ are uniform, so that only the DMI-mediated mechanisms remain. Since $\mathbf{B}_D \| z$ in CrSb(11-20), $\mathbf{B}_D \times \boldsymbol{\sigma}$ lies along the easy axis. At $3.25 \times 10^{10}$ A/cm$^2$, about 75% of the runs end in the state favored by the DMI-mediated FL field, as determined by the sign of $J$ [Fig. 2(g)]. This state is kept in about 99% of the runs, whereas $\mathbf{n}$ leaves the other state, rotates under the uniform DL torque, and ends in either state with nearly equal probability. This preference vanishes for $D=0$ and reverses for $-D$ [Fig. 2(h); Sec. S6]. The DMI-mediated ADL mechanism is too weak to contribute here (Sec. S2), but model simulations with a larger DMI and a smaller damping confirm its threshold and polarity dependence (Sec. S6).

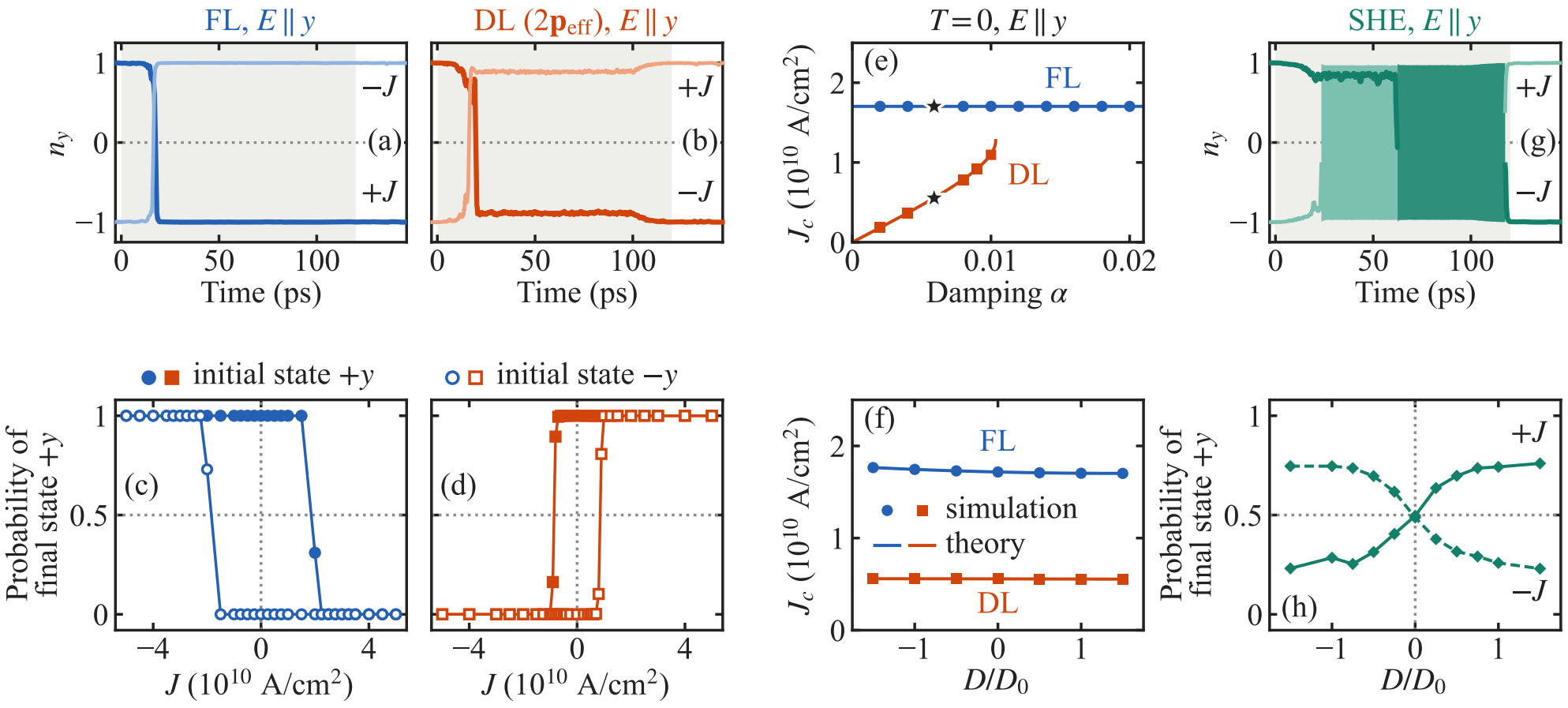

FIG. 2. Current-polarity-dependent switching of CrSb(11-20) for $E \| y$ under the FL torque, DL torque, or SHE-SOT alone. The DL torque is evaluated using twice the calculated $\mathbf{p}_{\mathrm{eff}}$. Simulations include a random thermal field at 300 K, except in (e) and (f), where $T = 0$. (a), (b), and (g) Time evolution of $n_y(t)$ under $\pm J$ pulses with $J = (2.5, 1.5, 3.25) \times 10^{10}$ A/cm$^2$, respectively. Dark (light) curves denote the $+y$ ($-y$) initial state; the shaded region marks the 100-ps current pulse, and the filled areas in (g) show where $\mathbf{n}$ rotates. (c) and (d) Probability of ending in the $+y$ state. (e) and (f) Critical current $J_c$ for the FL (blue) and DL (red) torques versus damping $\alpha$ (stars: calculated $\alpha$) and DMI ($D_0$: calculated value). Dots: simulation; lines: theory without fitting parameters (Sec. S4). Above $J_c$, the initial state is unstable. (h) Probability as in (c) and (d), but for the SHE-SOT at $J = \pm 3.25 \times 10^{10}$ A/cm$^2$, averaged over both initial states.

*Deterministic switching under competing FL and DL torques*—Either torque alone thus writes the state selected by the current polarity, the DL torque at twice the calculated $\mathbf{p}_{\mathrm{eff}}$. Figure 3(a) shows the final states when both torques act simultaneously at their calculated values: at large currents, the final state is random. Here, each torque is assumed to follow the moment of its own sublattice [31–33] (Sec. S3). The criterion for the individual FL or ADL mechanism is thus necessary but not sufficient when both contribute. As discussed above, torques that favor the same state cooperate and write it deterministically (Sec. S5). Because $\mathbf{B}_s^{\text{eff}}$ and $\mathbf{p}_{\text{eff}}$ are antiparallel in CrSb(11-20) (Table I), the direct FL and direct ADL mechanisms compete: for $J > 0$, the FL torque destabilizes the $+y$ state, whereas the DL torque destabilizes the $-y$ state. The DL torque is too weak to switch $\mathbf{n}$ on its own, but the FL torque holds $\mathbf{n}$ close to $-y$, where the antidamping is strongest. At large currents, neither state is therefore stable, $\mathbf{n}$ rotates during the pulse, and the final state is random.

The competition is resolved if one torque dominates, which can be achieved in two ways. First, the magnetic parameters can strengthen one mechanism relative to the other [Fig. 3(b)]. The FL threshold is proportional to the anisotropy but independent of $\alpha$, whereas the ADL threshold increases with $\alpha$ but not with the anisotropy. A larger $\alpha$ or a smaller anisotropy thus favors the FL torque, whereas a larger anisotropy favors the DL torque, so that the currents write the opposite states. The calculated values (star) lie between the two regions. A stronger DL torque has the same effect as a larger anisotropy: doubling the calculated $\mathbf{p}_{\text{eff}}$, as in Fig. 2, more than halves the threshold of the DL torque but leaves that of the FL torque nearly unchanged, and positive (negative) currents write $+y$ ($-y$) with a probability of 89%–100% between $1 \times 10^{10}$ and $5 \times 10^{10}$ $\text{A/cm}^2$ (Fig. S3; Appendix B).

Second, the direction of the current changes the contributions of the two torques at fixed magnetic parameters [Fig. 3(c)]. A current component along $x$ adds $\mathbf{B}_s^{\text{eff}}$ and $\mathbf{p}_{\text{eff}}$ that are parallel to each other and perpendicular to the easy axis (Table I). The FL torque then tilts $\mathbf{n}$ toward $J\mathbf{B}_s^{\text{eff}}$, where the DL torque raises the damping of both states. For currents at 20°–40° from $x$, the antidamping is thus suppressed, and the FL torque due to the component along $y$ writes $-y$ ($+y$) for positive (negative) currents. Closer to $x$, this component is too small to switch $\mathbf{n}$; closer to $y$, the final state becomes random again. The state can still be selected by the polarity of the current.

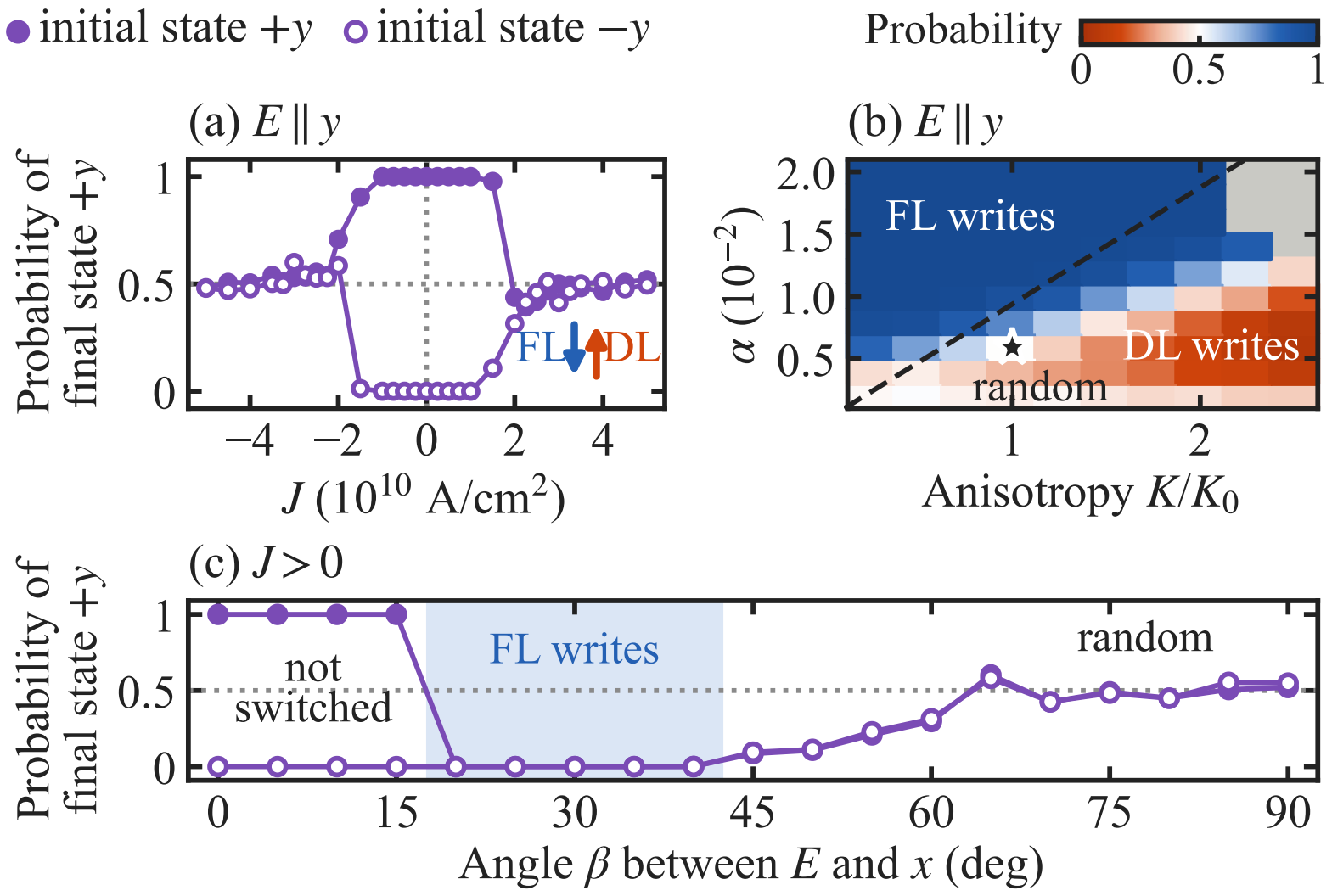

FIG. 3. Switching dynamics under both FL and DL torques in CrSb(11-20). (a) Probability of ending in the $+y$ state for $E \parallel y$ and the calculated values. Arrows mark the states favored by the FL and DL torques for $J > 0$. (b) Probability of ending in the state favored by the FL torque (blue) instead of the DL torque (red) for $E \parallel y$ at $|J|=5\times10^{10}$ A/cm$^2$ versus $\alpha$ and anisotropy $K/K_0$ (common factor of $B_{\mathrm{K}x}$ and $B_{\mathrm{K}y}$; $K_0$: calculated value). Star: calculated values; dashed line: equal thresholds of both torques; gray: not switched. (c) Same as (a) at $J=5\times10^{10}$ A/cm$^2$ versus the angle $\beta$ between $E$ and $x$.

*Relation to experiments*—The criterion $\mathbf{n}\cdot(\mathbf{B}_{\mathrm{D}}\times\boldsymbol{\sigma})\neq 0$ explains why a current along [0001] switches W/CrSb(11-20) without a magnetic field, whereas CrSb(1-100)/Pt requires an external field [10]. In these 30-nm-thick films, the easy axis lies along [0001] [46] and only the SHE-SOT acts (Appendix C). In CrSb(11-20), $\mathbf{B}_{\mathrm{D}} \parallel z$, so $\mathbf{B}_{\mathrm{D}}\times\boldsymbol{\sigma}$ lies along the easy axis, and the DMI-mediated FL mechanism favors the state determined by the current polarity, as in Figs. 2(g) and 2(h). By contrast, in CrSb(1-100), $\mathbf{B}_{\mathrm{D}} \parallel \boldsymbol{\sigma}$, so $\mathbf{B}_{\mathrm{D}}\times\boldsymbol{\sigma}=0$ and both current polarities leave the final state random, consistent with the experiments. Reference [10], whose model contains only the DL torque, attributes the field-free switching to unequal DMI energies of the two states. In our theory, the DL torque changes only the damping and leaves these energies equal, whereas the FL torque makes them unequal. Finally, the simulated current densities cannot be directly compared with experiments, because domain-wall motion and the temperature dependence of the magnetic parameters are not included (Appendix C).

In summary, we have established a general theory of current-induced Néel vector switching in two-sublattice antiferromagnets. We reveal four current-polarity-controlled switching mechanisms: the direct FL and ADL torques, together with their DMI-mediated counterparts. Applying this framework to ultrathin CrSb(1-100) and CrSb(11-20) films confirms our theory. In CrSb(11-20), competing FL and DL torques switch deterministically only if one dominates, which the anisotropy, the damping, or the current direction can achieve. Our work provides a unified picture for current-induced switching in antiferromagnets and can be extended to spin-torque antiferromagnetic oscillators and noncollinear antiferromagnets.

*Acknowledgments.*—This work was supported by the National Natural Science Foundation of China (Grants No. T2394475, No. T2394470, and No. 12674139) and the National Key Research and Development Program of China (Grant No. 2024YFA1611200).

*Data availability.*—The data that support the findings of this article are not publicly available. The data are available from the authors upon reasonable request.

*Conflicts of Interest.*—The authors declare no conflict of interest.

## End Matter

*Appendix A: Spin-flop and current-polarity-independent switching.*—The spin groups for CrSb(1-100) and CrSb(11-20) are ${}^2m{}^1m{}^22$ and ${}^2m{}^2m{}^12$, respectively. Table I compares $\mathbf{B}_s^{\text{eff}}$ and $\mathbf{p}_{\text{eff}}$ with the simulated final states for all four cases. Figure 4 shows the three cases in which neither $\mathbf{B}_s^{\text{eff}}$ nor $\mathbf{p}_{\text{eff}}$ has a component along the easy axis. In CrSb(1-100), the FL torque alone induces only a spin flop toward the hard axis, after which $\mathbf{n}$ relaxes randomly to $+y$ or $-y$ [Figs. 4(a) and 4(b); Appendix B]. Meanwhile, the DL torque alone selects neither state for $E \| x$ [Fig. 4(d)], whereas for $E \| y$ $\mathbf{n}$ switches from $-y$ to $+y$ for both current polarities $+J$ and $-J$ [Figs. 4(e) and 4(h)]. Thus, CrSb(1-100) can be switched by the current direction (writing from $+y$ to $-y$ requires $E \| x$ and both FL and DL torques), but not by the current polarity. By contrast, in CrSb(11-20) with $E \| x$, the torques only tilt $\mathbf{n}$ toward the hard axis, and both states remain unchanged [Figs. 4(c), 4(f), and 4(i)]. Under the SHE-SOT alone, the current polarity cannot select the state of CrSb(1-100) either, because $\mathbf{B}_D$ is parallel to the easy axis.

TABLE I. Directions of the current-induced fields and the staggered DL vector $\mathbf{p}_{\mathrm{eff}}$ for $J > 0$ and the final state after applying a current pulse with the FL torque, the DL torque, or both FL and DL torques (K: initial state kept unchanged; R: no definite final state; details in Secs. S4 and S5). Mechanisms of switching: SF (spin flop), CPIS (current-polarity-independent switching), and CPDS (current-polarity-dependent switching). The last row is the simulation result with twice the calculated $\mathbf{p}_{\mathrm{eff}}$.

| | **Easy axis** | **DMI $\mathbf{B}_{\mathbf{D}}$** | $\mathbf{B}_{\mathrm{u}}$ | $\mathbf{B}_{\mathrm{s}}^{\mathrm{eff}}$ | $\mathbf{p}_{\mathrm{eff}}$ | FL | DL | FL + DL |
|---|---|---|---|---|---|---|---|---|
| (1-100), $E \parallel x$ | $y$ axis | $+\hat{y}$ | $-\hat{y}$ | 0 | 0 | SF, R | SF, R | CPIS, $-\hat{y}$ |
| (1-100), $E \parallel y$ | | | $+\hat{x}$ | $-\hat{z}$ | $\hat{z}$ | SF, R | CPIS, $+\hat{y}$ | CPIS, $+\hat{y}$ |
| (11-20), $E \parallel x$ | $y$ axis | $-\hat{z}$ | $+\hat{y}$ | $-\hat{x}$ | $-\hat{x}$ | K | K | K |
| (11-20), $E \parallel y$ | | | $+\hat{x}$ | $-\hat{y}$ | $\hat{y}$ | CPDS, $-\hat{y}$ | K | R |
| (11-20), $E \parallel y$, $2\mathbf{p}_{\mathrm{eff}}$ | | | $+\hat{x}$ | $-\hat{y}$ | $\hat{y}$ | CPDS, $-\hat{y}$ | CPDS, $+\hat{y}$ | CPDS, mostly $+\hat{y}$ |

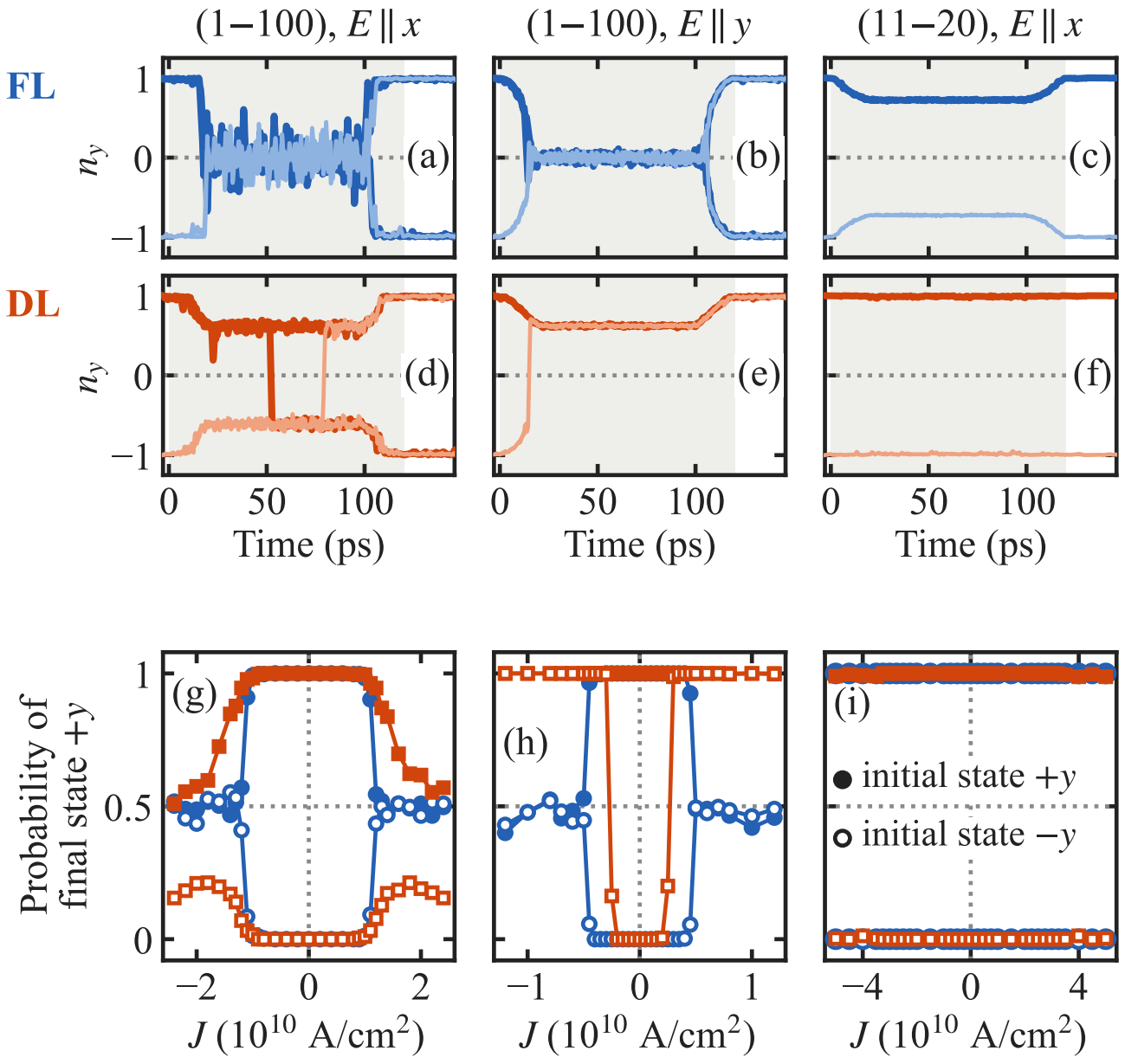

FIG. 4. Simulation results for spin-flop and current-polarity-independent switching under FL or DL torque alone, obtained from stochastic spin-dynamics simulations including a random thermal field at 300 K. (a)–(c) Time evolution of $n_y(t)$ under the FL torque at $J = (1.6, 0.8, 3) \times 10^{10}$ A/cm$^2$, respectively; (d)–(f) same as (a)–(c) but under the DL torque at $J = (1.6, 0.5, 3) \times 10^{10}$ A/cm$^2$, respectively. Dark (light) curves denote the $+y$ ($-y$) initial state, with two runs per initial state shown in (a), (b), and (d) and one run per initial state in (c), (e), and (f); the shaded region marks the current pulse duration. (g)–(i) Probability of ending in the $+y$ state under the FL (blue circles) and DL (red squares) torques. Filled (open) symbols denote the $+y$ ($-y$) initial state.

*Appendix B: Thresholds and selection by current direction.*—In (1-100) with $E \| x$ the FL torque alone turns $\mathbf{n}$ from $y$ to $x$ at

$$J_c = \frac{\sqrt{2B_{\mathrm{exc}}\,\Delta B_{\mathrm{K}} - B_{\mathrm{D}}^2}}{|x_{21}|} = 1.35 \times 10^{10}\ \mathrm{A/cm^2}, \tag{B1}$$

where $\Delta B_{\mathrm{K}} = B_{\mathrm{K}x} - B_{\mathrm{K}y}$. This torque does not distinguish $+y$ from $-y$, but its combination with the DL torque does. Once $\mathbf{n}$ tilts toward $\pm x$, the DL coefficient $y_{12}$ [Eq. (S10), Table S4] adds the uniform field $-Jy_{12}n_x\hat{x}$, whose interference with that of $x_{21}$ gives the term $\varepsilon_{\mathrm{sel}} = J^2 x_{21} y_{12} n_y n_x^2 / B_{\mathrm{exc}}$ in Eq. (4). This term is even in $J$ and favors $n_y < 0$, so that the state $-y$ only tilts toward $x$. With all self-torques the state $+y$ disappears at

$$J_c^+ \simeq \frac{\sqrt{(2B_{\mathrm{exc}}\,\Delta B_{\mathrm{K}} - B_{\mathrm{D}}^2)(2B_{\mathrm{exc}}|B_{\mathrm{K}y}| - B_{\mathrm{D}}^2)}}{2B_{\mathrm{exc}}\sqrt{|(y_9 + \delta)(y_7 + \delta)|}} = 1.32 \times 10^{10}\ \mathrm{A/cm^2} \tag{B2}$$

with $\delta = B_{\mathrm{D}}(y_6 - y_{12})/(2B_{\mathrm{exc}}) = -0.35$. The complete expression (Sec. S4) and the LLG equations both give $1.27 \times 10^{10}\ \mathrm{A/cm^2}$. With both torques, none of 32 000 runs at $|J| \geq 1.2 \times 10^{10}\ \mathrm{A/cm^2}$ failed to write $-y$ at 300 K (Sec. S5). For $E \| y$ the FL torque alone turns $\mathbf{n}$ to the $z$ axis at

$$J_c = \frac{|B_{\mathrm{K}y}| - B_{\mathrm{D}}^2/(2B_{\mathrm{exc}})}{|x_{32} - x_{12}B_{\mathrm{D}}/(2B_{\mathrm{exc}})|} = 6.32 \times 10^{9}\ \mathrm{A/cm^2}. \tag{B3}$$

The term $B_{\mathrm{D}}^2/(2B_{\mathrm{exc}})$ is subtracted here, because $\mathbf{B}_{\mathrm{D}}$ lies along the easy axis. The LLG equations reproduce Eqs. (B1) and (B3) within 1%. In (11-20) with $E \| y$ the FL torque removes $+y$ and the DL torque $-y$ at

$$J_c = \frac{|B_{\mathrm{K}y}| + B_{\mathrm{D}}^2/(2B_{\mathrm{exc}})}{|x_{22} + x_{12}B_{\mathrm{D}}/(2B_{\mathrm{exc}})|} = 1.54 \times 10^{10}\ \mathrm{A/cm^2}, \tag{B4}$$

$$J_c = \frac{\alpha(2B_{\mathrm{exc}} + B_{\mathrm{K}x} - 2B_{\mathrm{K}y})}{|\Pi(\hat{y})|} = 1.07 \times 10^{10}\ \mathrm{A/cm^2}, \tag{B5}$$

respectively. Beyond the lowest order in $\mathbf{m}_i$, four potentials take the place of $\mathbf{B}_{\mathrm{s}}$, $\mathbf{B}_{\mathrm{u}}$, $\mathbf{p}$, and $\mathbf{q}$ (Sec. S4). Here $\Pi(\hat{y}) = 9.9$ mT per $10^7\ \mathrm{A/cm^2}$ is $\mathbf{n} \cdot \mathbf{p}_{\mathrm{eff}}$ at $\mathbf{n} = \hat{\mathbf{y}}$ with the complete angular dependence of the torque (Sec. S4). Equation (B4) contains only the lowest order; the LLG equations with the complete FL torque give $1.70\times10^{10}$ A/cm$^2$. With all torques they give $1.21\times10^{10}$ A/cm$^2$ for $-y$, more than Eq. (B5) because the uniform part of the DL torque tilts $\mathbf{n}$ toward $z$, and $1.55\times10^{10}$ A/cm$^2$ for $+y$. Above both currents no state is stable. With twice the calculated $\mathbf{p}_{\text{eff}}$, these currents are $5.6\times10^{9}$ A/cm$^2$ for $-y$ and $1.52\times10^{10}$ A/cm$^2$ for $+y$, so that between them only $+y$ is stable (Fig. S3). The DL torque alone then gives $5.5\times10^{9}$ A/cm$^2$, in agreement with the theoretical threshold $2\alpha B_{\text{exc}}/|\mathbf{n}\cdot\mathbf{p}_{\text{eff}}| = 5.3\times10^{9}$ A/cm$^2$. Its antidamping is largest at a finite tilt of $\mathbf{n}$, where it compensates $\alpha = 0.0104$ [Fig. 2(e)] or, for the calculated $\mathbf{p}_{\text{eff}}$, 0.0051. The thresholds for the calculated $\mathbf{p}_{\text{eff}}$ at $\alpha/2$ and for twice $\mathbf{p}_{\text{eff}}$ at $\alpha$ agree within 3%. At 300 K, all simulations follow the current polarity for $|J| \geq 2.25\times10^{10}$ A/cm$^2$ (FL torque alone) and $|J| \geq 1\times10^{10}$ A/cm$^2$ (DL torque alone, twice the calculated $\mathbf{p}_{\text{eff}}$).

In CrSb(1-100) the DL torque turns the spin flop into deterministic switching. For $E \| y$, $\mathbf{p}_{\text{eff}} \simeq \mathbf{p} = 65\hat{z}$ is large but perpendicular to the easy axis. The coefficient $y_5 = -19.8$, equal on both sublattices, tilts $\mathbf{n}$ in the $y$-$z$ plane, for $J > 0$ toward $+z$ near $+y$ and toward $-z$ near $-y$. The state near $+y$ thus acquires a component parallel to $J\mathbf{p}$ and is stabilized, whereas the state near $-y$ becomes unstable when

$$J|p_z|\sin\left[\arctan\frac{J|y_5|}{|B_{\mathrm{K}y}|}\right] = 2\alpha B_{\text{exc}}, \tag{B6}$$

i.e., at $4.0\times10^{9}$ A/cm$^2$ [Figs. 4(e) and 4(h)]. The staggered field of $x_{32}$ increases the tilt near $-y$ and reduces that near $+y$. It lowers the threshold to $3.2\times10^{9}$ A/cm$^2$. Tilts and torque change sign with the current, so both polarities write from $-y$ to $+y$ [Fig. 4(h)], whereas for $E \| x$ both write $-y$ (Table I; Sec. S5). Of the runs from $-y$, up to 2% fail, and more for a smaller $\alpha$ (Sec. S5).

*Appendix C: Comparison with experiments.*—In the 30-nm-thick films of Ref. [10], the easy axis lies along [0001] [46] and every interior Cr atom is an inversion center. We therefore exchange $B_{\mathrm{K}x}$ and $B_{\mathrm{K}y}$ and retain only the SHE-SOT with $\boldsymbol{\sigma} \| y$ (Sec. S8). As for the critical current densities, switching in our simulations occurs via coherent rotation of the Néel vector, and we have not considered domain-wall motion, which should yield much lower values. In addition, we use magnetic parameters at $T=0$ K; the exchange $B_{\mathrm{exc}}$, the DMI $B_{\mathrm{D}}$, and the anisotropy field $B_{\mathrm{K}}$ should decrease significantly at finite temperature and thereby further reduce the critical current density.